\documentclass[conference]{IEEEtran}
\usepackage{mathptmx}
\usepackage{amsmath}
\usepackage{amssymb}
\usepackage{soul}\setuldepth{article}
\usepackage{comment}
\usepackage{graphicx}
\usepackage{tabularx}
\usepackage{booktabs}
\usepackage{makecell}
\usepackage{pifont}
\newcommand{\xmark}{\ding{55}}
\newcommand{\cmark}{\ding{51}}

\def\hb{\hbox to 11.5 cm{}}
\ifCLASSINFOpdf
\else
\fi

\usepackage{array}

\usepackage{url}

\usepackage{eso-pic}
\begin{document}
\AddToShipoutPictureBG*{%
  \AtPageUpperLeft{%
    \put(\LenToUnit{\dimexpr(\paperwidth-\textwidth)/2\relax},\LenToUnit{-0.62in}){%
      \parbox[b]{\textwidth}{\centering\scriptsize
        Accepted for presentation at the International Conference on Internet of Things, Data and Cloud Computing (ICC'27), Oxford, UK, 22--23 March 2027.\\
        This work has been submitted to the IEEE for possible publication. Copyright may be transferred without notice, after which this version may no longer be accessible.}}}}
\title{A TLA+ Approach to Verifiable Temporal Compliance of Event-Driven Systems: A GDPR Case Study}

\author{\IEEEauthorblockN{Tianxiang Lu and Ralf Kneuper and Ulrich John and Petra Beenken}
\IEEEauthorblockA{IU International University of Applied Sciences, Germany\\
Emails: \{tianxiang.lu, ralf.kneuper, ulrich.john, petra.beenken\}@iu.org
}
}

\maketitle

\begin{abstract}
Temporal requirements in data-protection regulations, such as consent validity and the 72-hour breach-reporting deadline, are difficult to verify reliably using conventional rule-based or snapshot-based compliance checks. This paper presents a formal approach for temporal compliance assurance that combines the Data Privacy Vocabulary (DPV) with the \emph{Temporal Logic of Actions (TLA+)}.

We formalise selected GDPR requirements as temporal safety properties and use the TLC model checker to exhaustively explore the reachable state space of instantiated event scenarios. The model separates timestamped external events from state-driven transitions, allowing all orderings of simultaneous events in an observed event history to be explored and every violation to be reported as a counterexample trace. The approach detects missing and late breach reports as well as violations of consent-based processing.

To support auditability, counterexample traces are deterministically transformed into human-readable timelines, yielding a machine-checkable assurance layer for explicitly formalised legal requirements that is independent of the implementation producing the events.
\end{abstract}

\IEEEpeerreviewmaketitle
\section{Introduction}
Modern AI-enabled and cloud-based systems increasingly process personal data across distributed services, making data protection compliance an important dimension of trustworthy AI engineering. The EU AI Act additionally requires high-risk AI systems to technically allow the automatic recording of events (logs) over their lifetime (Art.~12 (1) AI Act) %
, so that event logs themselves become evidence to be checked against legal requirements. In such systems, compliance cannot be reduced to static configuration checks: the legality of processing may depend on the ordering and timing of events. For example, a legal basis for data processing, such as \emph{consent}, must be established \emph{before} processing begins, and a data breach must be reported \emph{within} 72 hours of its discovery. Such temporal dependencies are difficult to validate reliably using conventional testing or static compliance rules.

To address these challenges of temporal dependencies we therefore investigate formal temporal verification as an assurance mechanism for trustworthy AI and cloud systems. Rather than relying on an AI component to determine whether a system is compliant, our approach introduces a deterministic formal verification layer that checks system behaviour against machine-readable legal requirements.

In order to use the correct legal requirements we use the Data Privacy Vocabulary (DPV, a W3C community standard) \cite{Pandit-DPV-2024} as a standardised, machine-readable semantic foundation for representing data-protection concepts. Building on this, we employ the \emph{Temporal Logic of Actions (TLA+)} to formally model the dynamic behaviour of a system and the temporal requirements of the law. The TLC model checker then exhaustively explores the finite state space of the instantiated model and produces counterexample traces when a formalised compliance property is violated.

GDPR is used as a representative case study for this assurance approach. We formalise selected temporal requirements concerning consent validity
and data-breach reporting deadlines and demonstrate how event logs from an AI-enabled or cloud-based system can be mapped to the formal model. The resulting counterexamples identify not only that a modelled requirement is violated, but also the sequence and timing of events that lead to the violation. This provides an assurance boundary between potentially complex or probabilistic system components and machine-checkable compliance properties.

Our contribution is therefore not an automated legal interpretation of the GDPR, but a reusable formal-verification pattern for temporal compliance assurance in event-driven AI and cloud systems. The approach separates observed system behaviour from normative properties: event histories are represented as TLA+ inputs, domain concepts are grounded in DPV terminology, and temporal compliance requirements are expressed as independently checkable safety properties. The assurance claim is deliberately limited to the formalised requirements and the modelled event history.

The paper makes three contributions:
\begin{enumerate}
\item a modular DPV--TLA+ modelling pattern for representing temporal data-protection requirements and event-driven system behaviour;
\item a TLC-based verification approach for consent validity and breach-reporting deadlines, including both missing and late reporting scenarios, which scales to longer logs by checking each data subject and data item separately; and
\item a deterministic pipeline that transforms TLC counterexample traces into human-readable timelines to support auditing, published with regression tests for the model itself~\cite{lu2026gdprtla_code}.
\end{enumerate}

\section{Related Work}
The automation of legal reasoning has been a research topic for decades, evolving from early expert systems to modern AI. Our work is situated within this landscape, building on several key research directions while addressing a critical gap in a comprehensive, verifiable temporal model.

\textbf{Logic Programming and Rule-Based Systems:}
Early work in computational law often centred on \emph{logic programming} languages like Prolog, e.g., PROLEG~\cite{satoh_proleg_2023}. These systems excel at modelling legal rules as a set of static axioms and facts, making them powerful for \emph{rule-based reasoning}. They can effectively answer questions like, ``Is processing activity X lawful at this specific moment?'' However, they are generally less suited for reasoning about the \emph{temporal behaviour of a system as a whole}, as they lack the native semantics to verify properties across all possible future states, such as deadlines or event sequences that span multiple states. 

\textbf{Ontologies and Symbolic Knowledge Representation:}
Systems like ParSemKB~\cite{lu_parsemkb_2009} and the work of Bonatti
et al.~\cite{bonatti-real2020} leveraged ontologies to perform semantic
analysis and consistency checks on legal rules. PrOnto~\cite{palmirani_pronto_2018} models GDPR concepts, including legal bases and their duties, in OWL and LegalRuleML, and PROTON~\cite{papadakis_proton_2011} adds time points and
intervals to OWL ontologies; neither, however, checks deadlines against
the evolving state of a running system.

\textbf{Formal Methods and Temporal Logic:}
Formal methods, and in particular \emph{temporal logic}, provide a more rigorous approach to verifying system behaviour over time. TLA+, a specification language developed by Leslie Lamport, is a prime example. While it has been widely used for verifying the correctness of distributed systems~\cite{lamport_specifying_2002} and for safety assurance in P2P, IoT, blockchain and quantum systems~\cite{lu_formal_2026},
its application to legal requirements is more recent. Pardo et al.~\cite{pardo-model-checking2024} 
successfully modelled consent and its revocation under GDPR using TLA+, effectively demonstrating its verifiability. However, our research goes further by explicitly focusing on the \emph{granular modelling of legal deadlines}, which is a crucial aspect that previous TLA+ applications to law have not exhaustively addressed. Other formal systems like Temporal Equilibrium Logic (TEL)~\cite{cabalar_temporal_2007} 
also extend logic programming with temporal operators, providing an alternative but often more complex pathway to temporal reasoning.

\textbf{Runtime Verification:}
Checking a recorded event log against temporal properties is the setting
of offline runtime verification~\cite{leucker_brief_2009}. Arfelt et
al.~\cite{arfelt_monitoring_2019} formalise GDPR obligations, including
consent and its withdrawal, in metric first-order temporal logic and
monitor them over system logs with MonPoly~\cite{basin_monitoring_2015}.
Our approach differs in three respects: the state of legal bases,
processes and breaches is modelled explicitly in TLA+, so the same model
can serve design-time verification and log replay; TLC explores every
ordering of events that share a timestamp instead of a single linearised
log; and each violation is returned as a complete state trace that is
rendered directly as audit evidence. The price is that state-space
exploration, unlike online monitoring, grows with the number of
admissible orderings (Sect.~\ref{sec:scalability}).

\textbf{Emerging AI Approaches:}
\emph{Large Language Models (LLMs)} increasingly generate formal specifications, e.g.\ program specifications in SpecGen~\cite{ma_specgen_2025}. For TLA+, Bisharat et al.~\cite{Bisharat2026LLMTLA} evaluated 30 LLMs on 205 specifications, and Spencer et al.~\cite{Spencer2026TLAProver} use TLC as a reward signal for training and repair; in our own work, TLC first checked LLM-generated invariants~\cite{lu2026smartnets} and then drove the repair of LLM-generated TLA+ specifications~\cite{lu2026verifier}. Generation thus lowers the entry barrier, but semantic correctness still requires executable checking. 

\textbf{Comparison of Methodologies:}
\begin{table*}[t]
\centering
\caption{Comparison of computational law methodologies based on key features for temporal legal verification.}
\label{tab:method_comparison}
\begin{tabularx}
{0.8\textwidth}{|p{2.6cm}|p{1.3cm}|p{1.45cm}|p{0.8cm}|p{1.45cm}|X|}
\hline
\textbf{Method} & \textbf{Temporal Dynamics} & \textbf{Verifiability} & \textbf{Static Rules} & \textbf{Standards Compl.} & \textbf{Core Work} \\
\hline
\textbf{Logic Programming} & \xmark & \cmark & \cmark & \xmark & Prolog, PROLEG~\cite{satoh_proleg_2023} \\
\hline
\textbf{Ontologies} & \xmark & \xmark & \cmark & \cmark\;(W3C) & PrOnto~\cite{palmirani_pronto_2018}, PROTON~\cite{papadakis_proton_2011}, DPV~\cite{Pandit-DPV-2024} \\
\hline
\textbf{Formal Methods} & \cmark & \cmark & \cmark & \xmark & Lamport~\cite{lamport_specifying_2002}, Pardo et al.~\cite{pardo-model-checking2024} \\
\hline
\textbf{Runtime Verification} & \cmark & \cmark & \cmark & \xmark & Arfelt et al.~\cite{arfelt_monitoring_2019}, MonPoly~\cite{basin_monitoring_2015} \\
\hline
\textbf{Emerging AI (LLMs)} & \cmark & partial & \cmark & \xmark & SpecGen~\cite{ma_specgen_2025}, Bisharat et al.~\cite{Bisharat2026LLMTLA} \\
\hline
\textbf{Our Approach} & \cmark & \cmark & \cmark & \cmark & - \\
\hline
\end{tabularx}
\end{table*}
Table~\ref{tab:method_comparison} summarises these strands; our contribution
combines a standard vocabulary (DPV) with an executable temporal model
(TLA+) whose violations are reported as replayable traces.

\section{Modelling Background}
\subsection{Legal Requirements Modelled}
As an example for the discussion of (temporal) legal rules, we use selected requirements from the GDPR. The GDPR is the core legal framework set by the EU on the processing of personal data (in other contexts also called personally identifiable information PII). In order to focus on the very specific aspect of temporal legal rules, we will assume in this paper that all processing addresses personal data and is performed within the material and territorial scope of the GDPR. 

The legal requirements discussed in this paper concern the lawfulness of processing according to Art.\;6 (1) GDPR, and the notification of data breaches according to Art.\;33 GDPR.

Processing of personal data in general is forbidden, unless one of six conditions listed in Art. 6 (1) GDPR applies, including consent and contract which both will be used as examples in this paper. For all six conditions, their applicability to a specific case may change over time. In the case of consent, such consent may be given at some point in time, and possibly be withdrawn at some later point in time. As a result, processing of the data using this legal basis would only be allowed in the interval between giving and the withdrawal of the consent. 

The second legal requirement discussed is the notification of data breaches. If such a data breach occurs, for example if personal data are stolen or a laptop containing such data is lost, then this must be reported to the relevant supervisory authority ``without undue delay and, where feasible, not later than 72 hours'' as stated in Art. 33 (1) GDPR. 
For the case study, a dedicated action \emph{DetectDataBreach} is used as the modelled point at which the controller becomes aware of a reportable breach; the risk exception and delayed-notification justification are outside scope.

\subsection{The Data Privacy Vocabulary (DPV)} \label{s:DPV}
These legal terms like ``Personal Data'', ``Legal Basis'', etc. are modelled in the DPV. The DPV is produced by the W3C Data Privacy Vocabularies and Controls Community Group (DPVCG) and can be accessed via \url{https://dpvcg.org/}. 
Selected core concepts of DPV are dpv:DataSubject (the individual whose data is processed), dpv:PersonalData (Art.~4\,(1) GDPR), dpv:LegalBasis (Art.~6\,(1) GDPR) with, among others, dpv:Consent (Art.~6\,(1)\,(a)) and dpv:Contract (Art.~6\,(1)\,(b)), and dpv:Processing. The DPV has several enhancements for other European laws and different legislations. 

\subsection{A Short Introduction to TLA+}
Building on the DPV vocabulary introduced above, we use TLA+ to formally model the resulting concepts and their temporal evolution. TLA+ is well-suited for modelling concurrent and temporal systems because it allows us to define system states and transitions between them. This approach naturally captures the dynamic nature of legal norms, where legal validity changes over time based on a sequence of events.

In TLA+, a system is described by a specification and the properties it should satisfy. The specification consists of an initial state and actions that change it -- for instance, processing of personal data, or giving or withdrawing consent to such processing (see Sect.\;\ref{sub:timeutils} and \ref{sub:gdprtime}). 
\emph{Property} is a requirement that the system must satisfy; an \emph{invariant} is a state property that must hold in all reachable states. A state is reachable if it can be reached by some sequence of actions starting from the initial state. Properties can broadly be classified as \emph{safety} properties, which state that something bad must never happen, and \emph{liveness} properties, which state that something good must eventually happen.

In our model, the key property considered is a safety property: data processing is permitted only with a valid legal basis (see Sect.\;\ref{sub:properties}). 
In order to represent the normative character of legal regulations, we interpret invariants as requirements that must hold, but whose violations may nevertheless occur in a modelled system, just as real-world systems may violate legal regulations;
TLC checks whether such violations occur by comparing the properties against the specification.

Once the specification and the properties have been defined, the \emph{model checker} TLC (see Sect.\;\ref{sec:reasoning}) can verify them for a given configuration (called a \emph{model}), for example some sequence of events, much like testing software against a class of test cases. 

The data model of a TLA+ system consists of \emph{constants}, parameters that do not change with time (Sect.\;\ref{ssub:datamodel}); \emph{variables}, whose current values form the state of the system (Sect.\;\ref{ssub:variables}); and \emph{records}, structured values of constants or variables such as a legal basis.
TLA+ does not define a naming scheme; we use the following convention to clarify the distinction between data and types: constants and variables (data) start with lowercase letters, whereas data types (including records) start with uppercase letters.

\subsubsection{Trustworthy AI Assurance Perspective}

The role of TLA+ in our architecture is not to replace AI-based reasoning, but to provide a machine-checkable assurance boundary around system behaviour. 
Following a defence-in-depth principle, AI and application components, whose behaviour is difficult to characterise exhaustively, generate the behaviour, while the formal layer independently checks selected safety properties over its externally observable events, regardless of whether an event was produced by conventional software, an AI model, or an autonomous agent.

\subsection{Ontology-TLA+ Mapping}
\label{sub:ontology-mapping}
Building on the previous introduction to TLA+, Table~\ref{tab:dpv_mapping} establishes the correspondence between DPV ontology concepts and our TLA+ model structure. This mapping is crucial for semantic transparency: every legal concept is precisely mapped to a constant, variable, or typed record field in the formal model.

\begin{table}[ht]
\centering
\caption{Mapping of DPV Law/Ontology Concepts to TLA+ Model Elements}
\label{tab:dpv_mapping}
\renewcommand{\arraystretch}{1.1}
\setlength{\tabcolsep}{3.5pt}
\begin{tabular}{|p{3.2cm}|p{4cm}|}
\hline
\textbf{DPV Concept}     & \textbf{TLA+ Model Element} \\
\hline
dpv:DataSubject              & CONSTANT \texttt{DataSubjects} \\
dpv:PersonalData         & CONSTANT \texttt{Data} \\
dpv:LegalBasis              & Record \texttt{LegalBasis}  \\
dpv:Consent        & Field \texttt{type} in \texttt{LegalBasis} \\
dpv:Contract         & Field \texttt{type} in \texttt{LegalBasis} \\
dpv:Processing               & Record \texttt{Process} \\
dpv:DataBreachRecord               & Record \texttt{DataBreach} \\
dpv:DataBreachNotification               & Record \texttt{DataBreachReported} \\
\hline
\end{tabular}
\end{table}

\section{The TLA+ Solution}
Our TLA+ solution consists of the following modules, each extending the previous:
\begin{itemize}
    \item \texttt{TimeUtils} encodes real-world time, as TLA+ natively models logical time.
    \item \texttt{GDPR\_Time} models selected time-related requirements from GDPR.
    \item \texttt{GDPR\_Rules} consists of the safety properties required.
    \item \texttt{MC\_GDPR\_Time} (see Sec.~\ref{sec:reasoning}) instantiates concrete event scenarios, while scenario-specific TLC configurations select the formal properties from  \texttt{GDPR\_Rules} to be checked.
\end{itemize}
\subsection{TimeUtils}\label{sub:timeutils}
This foundational module defines a precise, granular representation of time. We use a \texttt{TimePoint} record with fields for year, month, day, hour and minute. 
We map each $tp\in\texttt{TimePoint}$ to minutes, enabling direct comparison and duration
calculations. The GDPR's 72-hour breach reporting deadline is expressed as:
\vspace{-1ex}

\begin{IEEEeqnarray*}{C}
Within72Hours(start\_time, end\_time) \triangleq \\
 (\text{ToMinutes}(end\_time) - \text{ToMinutes}(start\_time)) \le 72 \times 60
\end{IEEEeqnarray*}
A key aspect of our approach is how to handle the potentially infinite state space of time. 
The earliest timestamp in the input logs:
\vspace{-1ex}
\begin{IEEEeqnarray*}{C}
\text{MinTime}(events) \triangleq
\text{IF } events = \emptyset \text{ THEN } \text{FixedEndTime}
\\
 \text{ELSE CHOOSE } t \in \text{TimePoints}(events) :
\\
 \text{ToMinutes}(t) =
\text{Min}\{\text{ToMinutes}(t') :
t' \in \text{TimePoints}(events)\}
\end{IEEEeqnarray*}
\vspace{-1ex}

Since \texttt{TimePoint} contains only the observed timestamps and \texttt{FixedEndTime}, the state space is finite.

\textbf{Ordering, concurrency and out-of-order arrival.}
The model is insensitive to the order in which log entries arrive: the
guard $e.\text{time} = \text{MinTime}(\text{events})$ replays events in
timestamp order regardless of their position in the log. Events with
\emph{identical} timestamps are concurrent at the model's one-minute
resolution; TLC explores all of their orderings, and a property is
reported as violated if \emph{some} ordering violates it. This is a
conservative semantics: a consent and a processing start logged in the
same minute yield a counterexample in which processing precedes the
consent. Where a deployment needs a different policy, a deterministic
tie-break (e.g.\ legal-basis events before processing events) can be
added to the guard. Timestamps are assumed to be normalised to UTC by
the ingestion step; clock skew between services larger than the
resolution is outside the model and must be handled there, for instance
by widening the comparison by a known skew bound. Since
\texttt{ObservedEvents} is a set, two entries that agree in type, time,
subject and data are merged; logs that may contain such duplicates must
carry an event identifier.
\subsection{GDPR\_Time}\label{sub:gdprtime}
This core module abstracts an IT system from a GDPR perspective, emphasising temporal aspects. Simple concepts such as \texttt{DataSubjects} and \texttt{Data} are TLA+ constants with unspecified structure, instantiated arbitrarily in TLC, while complex concepts like \texttt{LegalBasis} and \texttt{Process} are \emph{records}, compositional data structures in TLA+.
 GDPR-relevant operations (e.g., \texttt{GiveConsent}) are modelled as actions that trigger state transitions. We distinguish two types of actions which will be discussed below: \emph{event-driven actions}, initiated by external triggers or system inputs, and \emph{state-driven actions}, triggered by changes resulting from other actions.  

To support compliance verification using TLC, each observed event is modelled as a record in \texttt{ObservedEvents}. The event set therefore represents the observed system history to be replayed by the model, rather than events generated by the verifier. Concrete values for \texttt{DataSubjects}, and \texttt{Data}, and \texttt{ObservedEvents} are supplied by each model configuration (see Sect.\;\ref{sec:reasoning}). For example, in one test scenario, ``Alice'' and ``Bob'' are modelled as \texttt{DataSubjects}, ``Alice's health report'' as \texttt{Data}, and a set of events logging its processing as part of \texttt{ObservedEvents}.

\subsubsection{Data Model}\label{ssub:datamodel}
For brevity, variables are represented by \texttt{vars} for later use; only records are shown:

\begin{IEEEeqnarray*}{ll}
\text{CONSTANTS} \quad 
& \text{DataSubjects}, \text{Data}, \text{ObservedEvents} 
\\
\text{vars} 
\triangleq {} 
& \langle \text{now}, \text{events},\text{processes}, \text{legalBases},
\\[-1ex]
&
\quad \text{rejected},\text{breaches} \rangle
\\
\text{TimePoint} \triangleq {} 
& \{ e.\text{time} : e \in \text{ObservedEvents} \}
\\[-1ex]
&\quad \cup \{ \text{FixedEndTime}\}
\\
\text{EventType} \triangleq {} 
& \{ \text{``StartProcessing''}, \text{``GiveConsent''},
\\[-1ex]
&\quad \text{``WithdrawConsent''}, \text{``StartContract''},
\\[-1ex]
&\quad \text{``EndContract''}, \text{``DataBreachDetected''},
\\[-1ex]
&\quad \text{``DataBreachReported''} \}
\\
\text{Event} \triangleq {} 
& [\text{type}: \text{EventType},\ \text{time}: \text{TimePoint},
\\[-1ex]
&\quad \text{subject}: \text{DataSubjects},\ \text{data}: \text{Data}]\\
\text{LegalBasis} \triangleq {}
& [\text{type}: \{\text{``Consent''},\text{``Contract''}\},
\\[-1ex]
&\quad \text{subject}: \text{DataSubjects},\ \text{data}: \text{Data},
\\[-1ex]
&\quad \text{start}: \text{TimePoint},\ \text{end}: \text{TimePoint}]
\\
\text{Process} \triangleq {}
& [\text{subject}: \text{DataSubjects},\ \text{data}: \text{Data},
\\[-1ex]
&\quad \text{start}: \text{TimePoint},\ \text{end}: \text{TimePoint}]
\\
\text{DataBreach} \triangleq {}
& [\text{event}: \text{Event},
\\[-1ex]
&
\quad \text{status}: \{\text{``Pending''},\text{``Reported''}\}]
\end{IEEEeqnarray*}

The relationship between LegalBasis and Process is not modelled here since it concerns the static rather than the temporal properties of the system and should therefore be modelled in the ontology rather than in TLA+, the focus of this paper.
Regarding the legal bases, we restrict ourselves to the discussion of consent and contract and their temporal properties, which is sufficient for our purposes. 
A \texttt{DataBreach} is represented by the event that detected it and a lifecycle status. A detected breach initially has status ``Pending''. A subsequent \texttt{DataBreachReported} event identifies the corresponding pending breach and changes its status to ``Reported''. Importantly, both detection and reporting are observed events contained in \texttt{ObservedEvents}; the model does not generate a report on behalf of the system. Consequently, a missing report remains pending while subsequent events advance \texttt{now}, allowing the 72-hour property to detect an overdue breach. Likewise, a report event occurring after the deadline represents a late report and is evaluated against the same temporal requirement.

\subsubsection{Variables and Initial State}\label{ssub:variables}
The TLA+ model defines several dynamic variables that represent the state of the system over time. These include 
\begin{itemize}
    \item \texttt{now}, tracking the progress of the event log
    \item \texttt{events}, the set of remaining events to be processed
    \item \texttt{processes}, the set of currently ongoing data processing activities
    \item \texttt{legalBases}, the set of valid legal justifications for processing
    \item \texttt{rejected}, observed events that could not be applied
    \item \texttt{breaches}, the set of data breaches that require reporting
\end{itemize}
\texttt{Init} defines the initial state by setting variables to their starting values. \texttt{InitialTime} is the earliest timestamp in \texttt{ObservedEvents}. 
\begin{IEEEeqnarray}{ll}
\label{eq-Init}
\text{Init} \triangleq {}
& \text{now} = \text{InitialTime} \land\ \text{events} = \text{ObservedEvents}
\nonumber\\[-1ex]
& \land \text{processes} = \{\}\land\ \text{legalBases} = \{\}
\nonumber\\[-1ex]
& \land \text{rejected} = \{\} \land\ \text{breaches} = \{\}.
\end{IEEEeqnarray}

\subsubsection{Event-Driven Actions}
The state can be updated by the following actions (state transitions) which are triggered by events. In TLA+ notation, the new state variable after a transition is marked by an apostrophe to distinguish it from the state before the transition. \texttt{UNCHANGED} denotes that these state variables listed remain unchanged by the action. 

The actions for \texttt{StartContract} and \texttt{EndContract} are defined similarly to the consent actions, with \texttt{EndContract} updating the end time of an existing contract in the same way \texttt{WithdrawConsent} updates the end time of a consent, hence omitted here.

\begin{IEEEeqnarray}{l}
\label{eq-StartProcessing}
\text{StartProcessing}(e) \triangleq {} 
e.\text{type} = \text{``StartProcessing''} \\[-1ex]
 \land \text{events'} = \text{events} \setminus \{e\} \IEEEnonumber\\[-1ex]
 \land \text{now'} = e.\text{time} \IEEEnonumber\\[-1ex]
 \land \text{processes'} = \text{processes} \IEEEnonumber\\[-1ex]
 \qquad \quad\cup \{[\text{subject} \mapsto e.\text{subject}, \text{data} \mapsto e.\text{data},\IEEEnonumber\\[-1ex]
 \qquad \qquad \text{start} \mapsto e.\text{time}, \text{end} \mapsto \text{FixedEndTime} ]\}\IEEEnonumber\\[-1ex]
 \land \text{UNCHANGED} \langle \text{legalBases}, 
  \text{breaches} \rangle \IEEEnonumber
\end{IEEEeqnarray}

\begin{IEEEeqnarray}{l}
\label{eq-GiveConsent}
\text{GiveConsent}(e) \triangleq {} 
 e.\text{type} = \text{``GiveConsent''} \\[-1ex]
 \land \text{events'} = \text{events} \setminus \{e\} \IEEEnonumber\\[-1ex]
 \land \text{now'} = e.\text{time} \IEEEnonumber\\[-1ex]
 \land \text{legalBases'} = \text{legalBases}\IEEEnonumber\\[-1ex]
  \quad \cup \{[\text{type} \mapsto \text{``Consent''}, \text{subject} \mapsto e.\text{subject},\IEEEnonumber\\[-1ex]
  \qquad \text{data} \mapsto e.\text{data}, \text{start} \mapsto e.\text{time},\text{end} \mapsto \text{FixedEndTime}]\} \IEEEnonumber\\[-1ex]
 \land \text{UNCHANGED} \langle \text{processes}, \text{breaches} \rangle\IEEEnonumber
\end{IEEEeqnarray}

\begin{IEEEeqnarray}{l}
\label{eq-WithdrawConsent}
\text{WithdrawConsent}(e) \triangleq {} e.\text{type} = \text{``WithdrawConsent''}
\\[-1ex]
 \land \exists c \in \text{legalBases}: \text{Open}(c, e)
\IEEEnonumber\\[-1ex]
\land \text{LET } c \triangleq \text{CHOOSE } c \in \text{legalBases}: \text{Open}(c, e) \ \text{IN}
\IEEEnonumber\\[-1ex]
 \qquad \text{legalBases'} = (\text{legalBases} \setminus \{c\})
\IEEEnonumber\\[-1ex]
 \qquad \qquad \cup \{[c \text{ EXCEPT } !.\text{end} = e.\text{time}]\}
\IEEEnonumber\\[-1ex]
\land \text{events'} = \text{events} \setminus \{e\} \land \text{now'} = e.\text{time} 
\IEEEnonumber\\[-1ex]
 \land \text{UNCHANGED} \langle \text{processes}, \text{breaches} \rangle\IEEEnonumber
\end{IEEEeqnarray}

Here, $\text{Open}(c,e)$ holds if $c$ is a consent of the subject and data of $e$
whose end is still \texttt{FixedEndTime}, so a consent that was withdrawn and later
granted again is closed correctly.

A data breach is introduced into the model through a
\texttt{DataBreachDetected} event. The corresponding event-driven action
creates a pending breach record. A subsequent
\texttt{DataBreachReported} event identifies the pending breach for the
same data subject and data and changes its status to \texttt{Reported}.
Here, \texttt{BreachMatchBySubjectData(e)} denotes the set of breach records whose subject and data match those of event $e$; \texttt{CHOOSE} selects a matching pending breach as the target of the state transition.
Thus, detection and reporting are represented as distinct events, while
the elapsed time between them is evaluated by the safety property
described in Sect.~\ref{sub:properties}.

\begin{IEEEeqnarray}{l}
\label{eq-DataBreachReported}
\text{DataBreachReported}(e) \triangleq {} e.\text{type} = \text{``DataBreachReported''}
\\[-1ex]
\land \exists b \in \text{BreachMatchBySubjectData}(e):
b.\text{status} = \text{``Pending''}
\IEEEnonumber\\[-1ex]
\land \text{LET breachToReport} \triangleq
\IEEEnonumber\\[-1ex]
\qquad \text{CHOOSE } b \in \text{BreachMatchBySubjectData}(e): 
\IEEEnonumber\\[-1ex]
\qquad \qquad \qquad b.\text{status} = \text{``Pending''}
\IEEEnonumber\\[-1ex]
\quad \text{IN} \quad \land \text{events'} =
\text{events} \setminus \{e\}
\IEEEnonumber\\[-1ex]
\qquad \quad \land \text{now'} = e.\text{time}
\IEEEnonumber\\[-1ex]
\qquad \quad \land \text{breaches'}
\IEEEnonumber\\[-1ex]
\qquad \qquad =
(\text{breaches} \setminus
\{\text{breachToReport}\})
\IEEEnonumber\\[-1ex]
\qquad \cup
\{[\text{breachToReport} \text{ EXCEPT!.status}
= \text{``Reported''}]\}
\IEEEnonumber\\[-1ex]
\land \text{UNCHANGED}
\langle \text{processes}, \text{legalBases}\rangle
\IEEEnonumber
\end{IEEEeqnarray}
\subsubsection{State-Driven Actions}
The helper function \texttt{HasLegalBasis(p)} determines whether a specific process \texttt{p} is justified by a valid legal basis at the current time. 
\texttt{HasLegalBasis} is the predicate behind the safety property
\emph{AllProcessingIsLawful} (Sect.~\ref{sub:properties}).

\begin{IEEEeqnarray}{l}
\label{eq:HasLegalBasis}
\text{HasLegalBasis}(p) \triangleq {} 
\exists l \in \text{legalBases}: p.\text{subject} \\[-1ex]
= l.\text{subject} \land p.\text{data} = l.\text{data} \IEEEnonumber\\[-1ex]
 \quad \land \text{TimeBetween}(l.\text{start}, l.\text{end}, \text{now}) \IEEEnonumber
\end{IEEEeqnarray}

The model detects processing without a legal basis but does not model its remediation.

Event-driven actions may only consume an event with the earliest
remaining timestamp:
\begin{IEEEeqnarray}{l}
\text{Next} \triangleq
  \big(\exists e \in \text{events}: e.\text{time} = \text{MinTime}(\text{events})
\IEEEnonumber\\[-1ex]
\qquad \land\ (\text{ApplyEvent}(e) \lor \text{RejectEvent}(e))\big)
\IEEEnonumber\\[-1ex]
\quad \lor\ \text{TerminateProcess} \lor \text{TimeAdvance}
\end{IEEEeqnarray}
where ApplyEvent is the disjunction of the seven event actions
(including \texttt{DetectDataBreach}) and \texttt{TimeAdvance} moves
\texttt{now} to the next event time or, once the log is exhausted, to
the end of the observation horizon \texttt{FixedEndTime}. The latter step
is what exposes violations that are never resolved, such as a breach that
is never reported or processing that continues after consent has ended.
An event whose precondition does not hold in the current state (e.g.\ a
withdrawal without an active consent) is consumed by
\texttt{RejectEvent} and recorded, and the invariant
\texttt{NoRejectedEvents} flags the log as malformed instead of silently
halting the replay.

Finally, a data processing system is modelled as a specification \texttt{Spec}:
\begin{equation}
\begin{aligned}
\texttt{Spec} \;\; \triangleq \;\; \texttt{Init} \;\land\; \Box[\texttt{Next}]_{vars}
\;\land\;
\texttt{WF}_{vars}(\texttt{Next})
\end{aligned}
\end{equation}
Here, \texttt{Init} constrains the initial state, while $\Box[\texttt{Next}]_{vars}$ requires that every state transition satisfies \texttt{Next}. 
Importantly, a valid transition is not necessarily legally compliant; compliance is assessed separately through the invariants in \texttt{GDPR\_Rules}.

\subsection{Safety Properties in \texttt{GDPR\_Rules}}\label{sub:properties}
In TLA+, legal rules considered in this work are specified as \emph{safety} properties, i.e., properties whose violation can be witnessed by a reachable state. 
A violation of such properties corresponds to a violation of the respective formalised GDPR requirement. We focus on safety properties because the legal requirements considered here primarily constrain what a system must \emph{not} do, rather than requiring that a particular event eventually occurs. %
We do not consider \emph{liveness} properties, which would express that certain desired events eventually occur (e.g., that an incident is eventually resolved).
The following properties correspond to key legal requirements from the GDPR.

The first rule, \emph{AllProcessingIsLawful}, ensures that every active data processing activity has a valid legal basis at the current time. This is a fundamental requirement of the GDPR, formalised below to check that for every process \texttt{p} in the set of \texttt{processes}, there exists a legal basis \texttt{l} in the \texttt{legalBases} set that matches the process's subject and data, and is valid at the \texttt{now}.

\begin{IEEEeqnarray}{l}
\text{AllProcessingIsLawful} \triangleq 
\\[-1ex]
 \forall p \in \text{processes}: \exists l \in \text{legalBases}: \IEEEnonumber\\[-1ex]
 \quad \quad p.\text{subject} = l.\text{subject} \land p.\text{data} = l.\text{data} \IEEEnonumber\\[-1ex]
 \quad \quad \land \text{TimeBetween}(l.\text{start}, l.\text{end}, \text{now})\IEEEnonumber
\end{IEEEeqnarray}

The second rule, \emph{LegalBasesHaveValidType}, is a simple check to ensure that any legal basis added to the model corresponds to one of the predefined, valid types, such as `Consent' or `Contract' (see Sec.~\ref{ssub:datamodel}). This prevents a legal basis with an invalid type from being introduced into the system.

The third rule, \emph{BreachReportedOnTime}, models the GDPR's 72-hour reporting requirement. Because the model treats \texttt{ObservedEvents} as the observed event history, a report is represented only by an explicit \texttt{DataBreachReported} event. A detected breach therefore remains \texttt{Pending} until such an event is processed. If no report event exists, subsequent events may advance \texttt{now} beyond the 72-hour deadline, causing the property to fail. A report event occurring after the deadline is likewise represented in the event history and results in a violation trace.

\begin{IEEEeqnarray}{l}
\text{BreachReportedOnTime} \triangleq
\;\forall b \in \text{breaches}: \IEEEnonumber\\[-1ex]
 (b.\text{status} = \text{``Pending''}
\Rightarrow \text{Within72Hours}(b.\text{event.time},\text{now})) \IEEEnonumber\\[-1ex]
 \land\;(b.\text{status} = \text{``Reported''}
\Rightarrow \exists e \in \text{ObservedEvents}: \IEEEnonumber\\[-1ex]
\qquad e.\text{type} = \text{``DataBreachReported''} \land \IEEEnonumber\\[-1ex]
\qquad e.\text{subject} = b.\text{event.subject} \land
e.\text{data} = b.\text{event.data} \land \IEEEnonumber\\[-1ex]
\qquad \text{Within72Hours}(b.\text{event.time},e.\text{time}))
\end{IEEEeqnarray}

\section{Reasoning and Validation}
\label{sec:reasoning}
\subsection{Model Checking and Validation Approach}
\label{sec:model_checking}
To validate the compliance of the scenario with the formal model, we utilise the \emph{TLC model checker}, which is a core component of the TLA+ ecosystem. 

The validation process involves defining a specific, finite scenario within a separate module called \texttt{MC\_GDPR\_Time}. For example, we can model a scenario involving a specific data subject, a specific piece of personal data, and a sequence of events such as consent being given, data being processed, and a potential data breach occurring.

In our context, TLC exhaustively explores the reachable state space induced by the instantiated event trace and the model's nondeterministic state-driven actions to detect and demonstrate possible violations of the legal properties.

We check key safety properties by letting TLC treat them as invariants, not because they always hold, but to force counterexamples when they are violated---mimicking how legal rules may be broken in real systems, though bad events still can occur. %

For each instantiated finite model, TLC exhaustively checks the reachable state space against the selected formal properties, providing assurance for the modelled behaviours rather than merely for the explicitly executed example trace. This assurance is conditional on the correctness and completeness of the formalised requirement, the correctness of the event-to-model mapping, and the scope of the instantiated model.

Moreover, event histories from external IT systems can be mapped to the model's \texttt{ObservedEvents} representation, allowing the same formal properties to be applied to retrospective compliance checks. %
An ingestion tool maps JSON event
logs to \texttt{ObservedEvents}; connectors to specific production
logging systems are outside this work. The model itself is
validated by regression tests on edge cases (leap-year and year
boundaries of the 72 h deadline, re-granted consent, malformed
logs) and by comparing its calendar arithmetic with Python’s
datetime on 314 dates.

\subsection{Auditability and Visualisation.}
Each counterexample is exported by TLC as a JSON trace
(\texttt{-dumpTrace json}) and converted by a deterministic script into a
timeline: milestones are the events consumed between consecutive states,
bars are the legal bases, processes and breaches of the final state, the
hatched interval is processing not covered by a matching legal basis or a
breach pending beyond its deadline, and a vertical line marks the state
in which TLC reports the violation. The horizontal axis is ordinal:
time points are equally spaced and labelled with their real timestamps,
since the scenarios span minutes, days and the observation horizon.

\begin{figure}[htbp]
    \centering
    \includegraphics[width=0.48\textwidth]{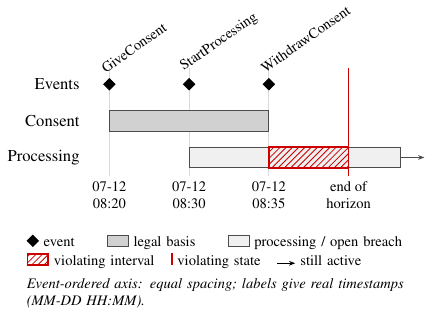}
    \caption{Counterexample for \emph{Consent withdrawn} (subject erni, data emaildata). Consent ends at 08:35 while processing continues; TLC reports the violation of \texttt{AllProcessingIsLawful} once time advances
to the end of the observation horizon (state~5).}
    \label{fig:gantt_consentwithdrawn}
\end{figure}

The complementary deadline-violation scenario
introduces a
\texttt{DataBreachDetected} event but no corresponding reporting event
within the allowed period. TLC therefore reaches a state in which the
breach remains \texttt{Pending} after the 72-hour limit, causing
\texttt{BreachReportedOnTime} to fail and yielding a counterexample trace.
Together with the timely-reporting scenario, this provides both a
compliant and a violating execution for the breach-reporting rule.

\subsection{Model Checking Results.}
Table~\ref{tab:gdpr_eval} summarises the evaluated scenarios. The breach cases deliberately distinguish two failure modes: a missing report event and an explicitly recorded report that occurs after the deadline. TLC exposes both as counterexample traces.

\begin{figure}[htbp]
    \centering
    \includegraphics[width=0.48\textwidth]{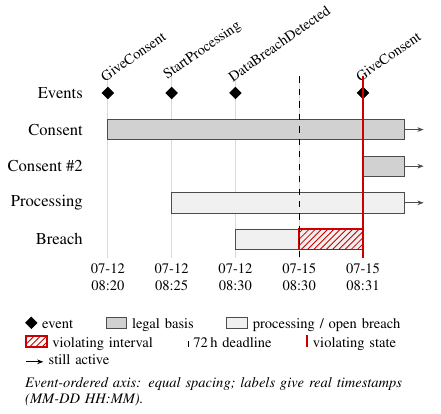}
    \caption{Counterexample for \emph{Breach report missing}. The log contains no report; its last event (a consent at 07-15 08:31) only supplies a time point one minute past the 72\,h deadline (dashed). The breach is still pending there, so TLC reports the violation of \texttt{BreachReportedOnTime} in state~5. Without that event, the violation is reported at the end of the observation horizon, as in Fig.~\ref{fig:gantt_consentwithdrawn}.}
    \label{fig:gantt_deadline}
\end{figure}

\subsection{Automated Compliance Pipeline}
\begin{figure}[htbp]
    \centering
    \includegraphics{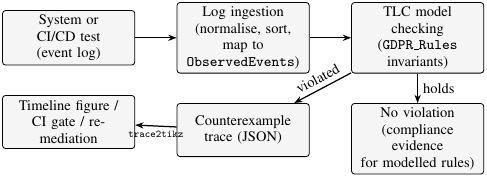}
    \caption{Automated compliance pipeline: from event log via TLC to counterexample timeline.}
    \label{fig:pipeline}
\end{figure}

Our approach is operationalised by an automated pipeline (Fig.~\ref{fig:pipeline}): Event logs or scenarios are transformed into model inputs; TLC verifies compliance properties; and a visualisation tool converts traces to timelines. The framework supports both CI/CD testing and post-hoc audit.

\begin{table}[htpb]
\centering
\caption{TLC results for the six scenarios (TLC~1.8.0, 1 worker).}
\label{tab:gdpr_eval}
\setlength{\tabcolsep}{3pt}
\begin{tabular}{@{}lcccl@{}}
\toprule
\textbf{Scenario} & \textbf{Result} & \textbf{States} & \textbf{Depth} & \textbf{Violating at state} \\
\midrule
Valid consent              & \cmark & 6  & 5 & -- \\
Breach reported within 72\,h & \cmark & 10 & 7 & -- \\
Missing consent            & \xmark & 2  & 2 & 2: processing starts \\
Consent withdrawn          & \xmark & 7  & 5 & 5: end of horizon \\
Breach report missing      & \xmark & 7  & 5 & 5: ${}+72$\,h${}+1$\,min \\
Breach reported late       & \xmark & 7  & 5 & 5: report ${}+73.5$\,h \\
\bottomrule
\end{tabular}
\\[0.5ex]{\footnotesize States: distinct states; every run completed in about 1\,s.}
\end{table}
\noindent

\subsection{Scalability}\label{sec:scalability}
For a log whose events carry pairwise distinct timestamps, the replay is deterministic up to bookkeeping steps, and the number of distinct states grows linearly with the log: synthetic compliant logs of 10, 40, 160 and 320 events produced 22, 82, 322 and 642 distinct states (TLC, 4 workers, 1--69\,s). Branching arises only from events that share a timestamp: a group of $k$
such events yields $2^{k}$ intermediate states (subsets of the group already applied), e.g.\ 514 states for two groups of 8 and 32\,770 for two
groups of 14. Since all properties relate only records of the same data subject and data item, the order of simultaneous events of different pairs cannot change a verdict; our tooling therefore checks each (subject, data) projection of a log in a separate, parallel TLC run, which leaves ties only within a pair (6 states per projection on the benchmark above). This is
sound only for per-pair properties and agreed with whole-log checking on all 360 verdicts of 120 random logs. Exhaustive model checking is thus a fit for audit replay and CI/CD gates over bounded scenarios, whereas
continuous monitoring of high-volume streams is better served by runtime
monitors~\cite{basin_monitoring_2015} that check the same properties.

\subsection{Limitations}
\label{sec:limitations}
The presented approach has several limitations. First, the formalisation covers only selected temporal requirements of the GDPR, in particular legal-basis validity and the 72-hour breach-reporting requirement; it is therefore not a complete GDPR compliance checker. Second, TLC establishes whether the instantiated TLA+ model satisfies the specified properties, but does not establish that the formalisation itself is a legally complete or correct interpretation of the GDPR. Third, exhaustive verification is conditional on the finite state space and event set defined by each model configuration and therefore does not directly establish compliance of an unrestricted real-world system. Finally, the approach assumes that relevant system events are correctly observed, timestamped, and mapped to \texttt{ObservedEvents}; it does not by itself guarantee the completeness, accuracy, or authenticity of the underlying logs. %

The modelling pattern extends to further time-bound obligations that
can be stated as ``event $A$ must be followed by event $B$ within
$\Delta$'': the right to erasure (Art.~17) and access requests
(Art.~15) both fall under the one-month response period of Art.~12(3),
which can be expanded by two further months; data retention limits
(Art.~5(1)(e)) are deadlines measured from the end of the purpose.
These additions require a calendar-month duration rather than a fixed
number of minutes, a model of the extension decision, and, for erasure,
an explicit \texttt{StopProcessing}/\texttt{EraseData} event, which the
current model lacks: processes end only at the observation horizon, so
processing that correctly stops at a withdrawal cannot yet be expressed.
Obligations that depend on purpose compatibility, risk assessment or
balancing tests (Art.~6(1)(f), Art.~6(4)) are not temporal in this sense
and remain outside the approach. Finally, legal bases are matched per
data subject and data item but not per purpose, although consent is
purpose-specific under Art.~6(1)(a); DPV's \texttt{dpv:Purpose} provides
the vocabulary for adding a purpose field to \texttt{LegalBasis} and
\texttt{Process}.
\section{Conclusion and Further Research}
This paper presented a modular TLA+ framework for temporal compliance assurance of event-driven systems, using selected GDPR requirements as a case study. DPV concepts provide the semantic vocabulary, while TLA+ represents the evolving system state and TLC exhaustively checks selected safety properties over instantiated event histories. The evaluation demonstrates that the model distinguishes compliant behaviour from violations involving missing legal bases, withdrawn consent, and both missing and late breach reporting, while producing reproducible counterexample traces for the latter.

Since legal norms and their interpretation change over time, future research will explore versioning of the formal legal models.
We plan to extend the model to more complex legal scenarios, 
such as the intricate rules governing data transfers to third countries or the interplay of multiple legal bases. The longer-term objective is to integrate the formal assurance layer into trustworthy AI and DevOps workflows. 
We have demonstrated such a verifier-in-the-loop architecture, in which TLC feedback drives the repair of LLM-generated TLA+ specifications~\cite{lu2026verifier}. Applying it to formalisations of legal requirements, where generated invariants must additionally be validated against legal interpretation, is the next step; the final assurance decision then remains grounded in machine-checkable formal properties.
\bibliographystyle{IEEEtran}
\bibliography{RRiL}
\end{document}